\documentclass[%
 aip,
 apl,
 amsmath,amssymb,
 reprint,%
]{revtex4-1}

\usepackage{graphicx}
\usepackage{dcolumn}
\usepackage{longtable}
\usepackage{bm}
\usepackage{xcolor}
\usepackage{hyperref}

\usepackage{comment}
\usepackage{xr}
\usepackage{natbib}
\begin{document}

\title{Coherent Control in Phase Space: Steering Dynamics with Protocols Designed via Optimal Transport}

\author{Jithin D. George}
\email{jithingeorge2023@u.northwestern.edu}
 \affiliation{Northwestern Argonne Institute of Science and Engineering, Evanston, IL 60208, USA}
\affiliation{Mathematics and Computer Science Division, Argonne National Laboratory, Lemont, IL 60439, USA}

\author{Sraddha Agrawal}
\email{sagrawal@anl.gov}
\affiliation{Center for Nanoscale Materials, Argonne National Laboratory, Lemont, IL 60439, USA}

\author{Stephen K. Gray}
\email{gray@anl.gov}
\affiliation{Center for Nanoscale Materials, Argonne National Laboratory, Lemont, IL 60439, USA}

\author{Emil Constantinescu}
\email{emconsta@anl.gov}
\affiliation{Mathematics and Computer Science Division, Argonne National Laboratory, Lemont, IL 60439, USA}

\author{Pierre Darancet}
\email{pdarancet@anl.gov}
\affiliation{Center for Nanoscale Materials, Argonne National Laboratory, Lemont, IL 60439, USA}
 \affiliation{Computational Science Division, Argonne National Laboratory, Lemont, IL 60439, USA}
 \affiliation{Northwestern Argonne Institute of Science and Engineering, Evanston, IL 60208, USA}

\date{\today}

\begin{abstract}

We demonstrate that differentiable gradient-based optimization approaches can derive optimal time-dependent electric fields in periodically-driven and dissipative classical systems. Our approach minimizes a Monte Carlo approximation of the sliced 2-Wasserstein distance between a target phase-space distribution and the distribution generated by the simulated dynamics, while optimizing a Fourier representation of the time-dependent drive. For periodically driven systems, target distributions can be constructed from stroboscopically sampled Poincar\'{e} maps, enabling control objectives defined by the dynamical phase-space structures associated with the resonances of the system. We apply the method to steer a driven Morse oscillator between time-dependent phase-space orbits, including targets located near chaotic regions. We further extend the approach to a dissipative first-principles-informed model of a material system and incorporate experimental requirements for low-energy and spectrally sparse driving fields. Our framework thus provides a practical route for optimizing time-dependent evolution in periodically driven matter.
\end{abstract}
\maketitle
\section{Introduction}

External electric fields can drive materials into transient structural states with properties distinct from equilibrium \cite{forst2011nonlinear,basov2017towards, zeng2025photo}. Designing time-dependent excitation protocols that reliably induce desired nonequilibrium states of matter has been a long-standing goal of coherent-control approaches \cite{warren1993coherent,judson1992teaching, rabitz2000whither, shapiro2003principles}. Recent work has used machine-learning approaches, including neuroevolution and reinforcement learning, to learn time-dependent control protocols for self-assembly \cite{Whitelam2020}, active matter \cite{casert2024learning}, nanoscale thermodynamic devices \cite{Whitelam2023,Whitelam2023_2,whitelam2026evolutionary}, quantum systems \cite{bukov2018reinforcement}, and light-induced phase transitions \cite{Agrawal2025}. Such approaches typically optimize task-specific rewards, such as the fidelity or yield of a final state, the work extracted, or hand-crafted features of the trajectory, computed from a simulated or measured evolution under the protocol. The choice of objective therefore largely determines which behaviors can be targeted. Not every desired behavior, however, is readily expressed as a scalar objective.

In periodically driven nonlinear systems, the relevant control target is frequently not a single final state but a dynamical phase-space structure, such as a periodic orbit, nonlinear resonance, or sustained inter-well motion. These systems can exhibit mixed regular and chaotic phase-space structure, naturally described by stroboscopic Poincar\'{e} maps \cite{lichtenberg1992regular,guckenheimer1983nonlinear,chirikov1979universal}. An analogous challenge arises in periodically driven quantum, or Floquet systems, in which the desired outcome may be a time-periodic Floquet mode rather than a stationary final state \cite{eckardt2017colloquium,oka2019floquet}. Consequently, pointwise distances to a reference state or time-registered trajectory may fail to capture the qualitative dynamical behavior of interest. The search for protocols is further complicated by high-dimensional, nonconvex control landscapes, especially near resonances and chaotic regions. Sampling-based strategies, including genetic algorithms, can identify effective protocols, but may require substantial sampling and do not naturally provide a differentiable direction.  A mathematical framework that represents dynamical targets quantitatively while remaining differentiable with respect to protocol parameters is therefore important both for designing experimentally feasible controls and for investigating the dynamical pathways, resonances, and phase-space structures that enable a controlled transformation.

In this manuscript, we introduce a differentiable protocol-optimization framework based on optimal transport suitable for the time-dependent evolution in periodically driven matter. Rather than comparing individual states or designing task-specific rewards, we compare distributions of phase-space
points generated by the dynamics, in particular stroboscopically sampled distributions in periodically driven systems.

 Optimal transport quantifies the minimal cost of transforming one probability distribution into another \cite{villani2009optimal,peyre2019computational}. Geometric approaches to protocol optimization have been developed in stochastic thermodynamics \cite{rotskoff2017geometric,chennakesavalu2023unified}, where minimum-dissipation protocols correspond to optimal-transport paths between probability distributions \cite{aurell2011optimal, zhong2024beyond}. In these settings, optimal transport describes how an ensemble is moved. In this work, it instead serves as an objective to compare the generated and target distributions. Optimal transport distances between distributions of states sampled along trajectories have been used in this way to identify parameters of chaotic systems from their invariant measures \cite{yang2023optimal}, to train surrogate models that preserve the invariant measures of chaotic attractors \cite{jiang2023training}, and to discover conserved quantities by comparing orbits \cite{lu2023discovering}. 

Specifically, we use a Monte Carlo approximation of the sliced 2-Wasserstein distance, which provides an efficient and geometrically meaningful measure of the discrepancy between these distributions \cite{bonneel2015sliced,kolouri2019generalized, xi2022distributional}. Combined with automatic differentiation through the dynamical simulation, this loss enables direct optimization of the Fourier representation of the driving field. Automatic differentiation has been used to optimize control protocols in quantum systems \cite{leung2017speedup,schafer2020differentiable} and in nonequilibrium thermodynamic systems \cite{engel2023optimal,chennakesavalu2021probing}. Here, we use it to steer deterministic systems towards desired structures in phase space.  The loss also accommodates regularization terms for experimentally relevant requirements, including reduced field energy and sparse spectral content.

We demonstrate the approach for undriven and periodically driven Morse oscillators, including transfer toward a target phase-space structure located near chaotic regions. We then apply the framework to a dissipative first-principles-informed model of a Bismuth phonon coordinate, where we reproduce sustained inter-well motion and refine the resulting drive to reduce its energy and number of Fourier modes. These results establish optimal-transport-based protocol optimization as a general approach for controlling dynamical phase-space structures in driven materials.

\section{Methodology}\label{sec:methodology}

In this paper, we focus on optimizing protocols $f(t)$ for systems described by the following class of dynamics.
\begin{align}
\quad& m\ddot{X} = -\frac{\partial U}{\partial X} + A(X) \cos(\Omega t) +  B(X)f(t) - m \gamma \dot{X} 
\label{eq:general_state_equation}
\end{align}

\noindent Here, the state of the system is defined by the phase-space coordinate 
$(X,P=m\dot{X})$. $U(X)$ is the potential energy, $A(X)\cos(\Omega t)$ is a baseline
periodic drive of driving period $T
=2\pi/\Omega$, $\gamma$ a damping coefficient, and $f(t)$ is a 
controllable external protocol that we seek to optimize. It represents a time-dependent input that 
can be engineered experimentally to steer the system, via the instantaneous, configuration-dependent coupling term $B(X)f(t)$.

Damping renders the dynamics non-Hamiltonian, and a general
optimized field $f(t)$ need not be periodic while it is active. In the
periodically driven calculations below, the control field is switched off
before the terminal trajectory is sampled, so that controlled and target
dynamics can be compared through their stroboscopic phase-space distributions constructed by sampling states at a
fixed phase of the baseline drive, separated by integer multiples of
$T$.

We cast the optimization of $f(t)$ as the minimization of an optimal-transport-based loss, 
which provides a geometrically meaningful measure of the distance between the distribution of states $\{\widetilde{X}_i\}$  distribution obtained by simulating Equation \ref{eq:general_state_equation} with the forcing $f(t)$  and the target distribution of states
$\{\widetilde{X}_i\}_\mathrm{target}$.

Specifically, we use the Wasserstein distance \cite{villani2009optimal, peyre2019computational}, which measures the minimum 
cost of transporting mass from one set of points to another. Let $\mathcal{X} = \{x_i\}_{i=1}^{N} 
\subset \mathbb{R}^d$ and $\mathcal{Y} = \{y_j\}_{j=1}^{M} \subset \mathbb{R}^d$ be two 
finite sets of points. Assuming the total mass of each set is 1 and equally distributed among 
its points, each $x_i \in \mathcal{X}$ carries mass $1/N$ and each $y_j \in \mathcal{Y}$ 
carries mass $1/M$. A transport plan $\mathbf{T} \in \mathbb{R}^{N \times M}$ is then defined as a non-negative matrix whose entry $T_{ij}$ represents the amount of mass transported from 
$x_i$ to $y_j$, subject to the marginal constraints
\begin{align}
    \sum_{j=1}^{M} T_{ij} = \frac{1}{N} \;\; \forall\, i, \qquad 
    \sum_{i=1}^{N} T_{ij} = \frac{1}{M} \;\; \forall\, j,
\end{align}
which enforce global conservation of mass. The $p$-Wasserstein distance between 
$\mathcal{X}$ and $\mathcal{Y}$ is then defined as the cost of the optimal transport plan,
\begin{align}
    \mathcal{W}_p(\mathcal{X}, \mathcal{Y}) = \left( \min_{\mathbf{T} \in \Pi(\mathcal{X}, \mathcal{Y})} 
    \sum_{i=1}^{N}\sum_{j=1}^{M} T_{ij} \|x_i - y_j\|^p \right)^{1/p},
    \label{eq:wasserstein}
\end{align}
where $\Pi(\mathcal{X}, \mathcal{Y})$ denotes the set of all transport plans satisfying the marginal constraints above. For $p = 1$, the Wasserstein distance is also known as the Earth Mover's distance \cite{rubner2000earth}.

For the problems in this paper, we define $f(t)$ as a forcing protocol composed of sine functions that turn off after a cutoff time $t_c$.
\begin{equation}
f(t)=
    \begin{cases}
        a_0 + \sum_{i = 1}^N a_i \sin(\omega_i t + \theta_i) & \text{if } t < t_c \\
        0 & \text{if } t \geq t_c
    \end{cases}
\end{equation}

We seek parameters $a_0, a_i, \omega_i, \theta_i$ that steer the system toward a 
target distribution of states $\mathcal{\widetilde{X}}_\mathrm{target} $ by minimizing Equation \ref{eq:opt_general}. Therefore, we solve the following optimization problem numerically.
\begin{align}
\min_{f(t)} \quad &
\widehat{\mathcal{SW}}_2
\left(\widetilde{X},\widetilde{X}_\mathrm{target}\right)
\label{eq:opt_general}\\
\textrm{s.t.} \quad&
m\ddot{X}
=
-\frac{\partial U}{\partial X}
+A(X)\cos(\Omega t)
+B(X)f(t)
-m \gamma\dot{X},
\end{align}
where $\widehat{\mathcal{SW}}_2$ denotes the finite-projection approximation of the sliced 2-Wasserstein distance defined later in Equation \ref{eq:sliced_wasserstein}.

In practice, computing the exact discrete Wasserstein distance requires solving an optimal-transport problem whose cost grows rapidly with the number of samples. For the squared Euclidean ground cost, $\mathcal{W}_2^2$ is piecewise differentiable with respect to the sample locations. If the optimal transport plan $\mathbf{T}^{\star}$ is locally unique, its gradient with respect to a source point $x_i$ is
\begin{align}
\nabla_{x_i}\mathcal{W}_2^2(\mathcal{X},\mathcal{Y})
=
2\sum_{j=1}^{M}T^{\star}_{ij}(x_i-y_j).
\label{eq:wasserstein_gradient}
\end{align}
By the chain rule, when $\mathcal{W}_2>0$,
\begin{align}
\nabla_{x_i}\mathcal{W}_2(\mathcal{X},\mathcal{Y})
=
\frac{1}{\mathcal{W}_2(\mathcal{X},\mathcal{Y})}
\sum_{j=1}^{M}T^{\star}_{ij}(x_i-y_j).
\end{align}
Nondifferentiability can occur at configurations where the optimal plan is nonunique or changes. Although exact discrete optimal transport is differentiable almost everywhere under generic conditions, repeatedly
solving the multidimensional transport problem and following its piecewise-smooth gradient is computationally cumbersome \cite{peyre2019computational,flamary2021pot}. 

Entropically regularized optimal transport, computed using the Sinkhorn algorithm \cite{cuturi2013sinkhorn}, and the sliced Wasserstein distance \cite{bonneel2015sliced,kolouri2019generalized} provide computationally convenient alternatives. We use the sliced 2-Wasserstein distance, which reduces the calculation to one-dimensional transport problems along random projection directions. For equally weighted one-dimensional samples of equal size, the optimal coupling is obtained by sorting. Away from ties, the sorting permutations are locally constant, so the
resulting loss is differentiable almost everywhere and can be incorporated directly into automatic-differentiation frameworks \cite{flamary2021pot} which is the path followed in this study.

Specifically, for a projection direction $\theta_k$ sampled uniformly from the unit sphere 
$\mathbb{S}^{d-1}$, the projected point sets are
\begin{align}
    \mathcal{X}_{\theta_k} = \{\langle \theta_k, x_i \rangle\}_{i=1}^{N} \subset \mathbb{R}, 
    \qquad 
    \mathcal{Y}_{\theta_k} = \{\langle \theta_k, y_j \rangle\}_{j=1}^{M} \subset \mathbb{R}.
\end{align}
Using $K$ projection directions sampled uniformly from
$\mathbb{S}^{d-1}$, we compute the following Monte Carlo approximation of
the sliced 2-Wasserstein distance:
\begin{align}
\widehat{\mathcal{SW}}_2(\mathcal{X},\mathcal{Y})
=
\left[
\frac{1}{K}
\sum_{k=1}^{K}
\mathcal{W}_2^2
\left(
\mathcal{X}_{\theta_k},
\mathcal{Y}_{\theta_k}
\right)
\right]^{1/2}.
\label{eq:sliced_wasserstein}
\end{align}
Thus, the squared one-dimensional 2-Wasserstein distances are averaged
over the sampled projections before the outer square root is taken. The
loss minimized in our calculations is 
$\widehat{\mathcal{SW}}_2$.

The parameters of all protocols discovered in this paper are given in Appendix A. The protocols themselves, the reference distributions, and the code to reproduce all figures are available in the Github repository \footnote{\url{https://github.com/Dirivian/OptimProtocols}}.

\section{Undriven Morse oscillator}

We begin with the Morse oscillator as a pedagogical example of the class of systems in 
Equation~\ref{eq:general_state_equation}, taking $A(X) = 0$ (undriven) and $\gamma = 0$ 
(undamped).

\begin{align}
    m\ddot{X} = -\frac{\partial U}{\partial X}, \quad
    U(X) = D\left(1 - e^{-\alpha X}\right)^2,
    \label{eq:morse_undriven_unforced}
\end{align}
where $m$ is the reduced mass, $D$ is the dissociation energy, $\alpha$ controls the width of the potential well.

 \begin{figure*}[t]
\centering
\includegraphics[width=\textwidth]{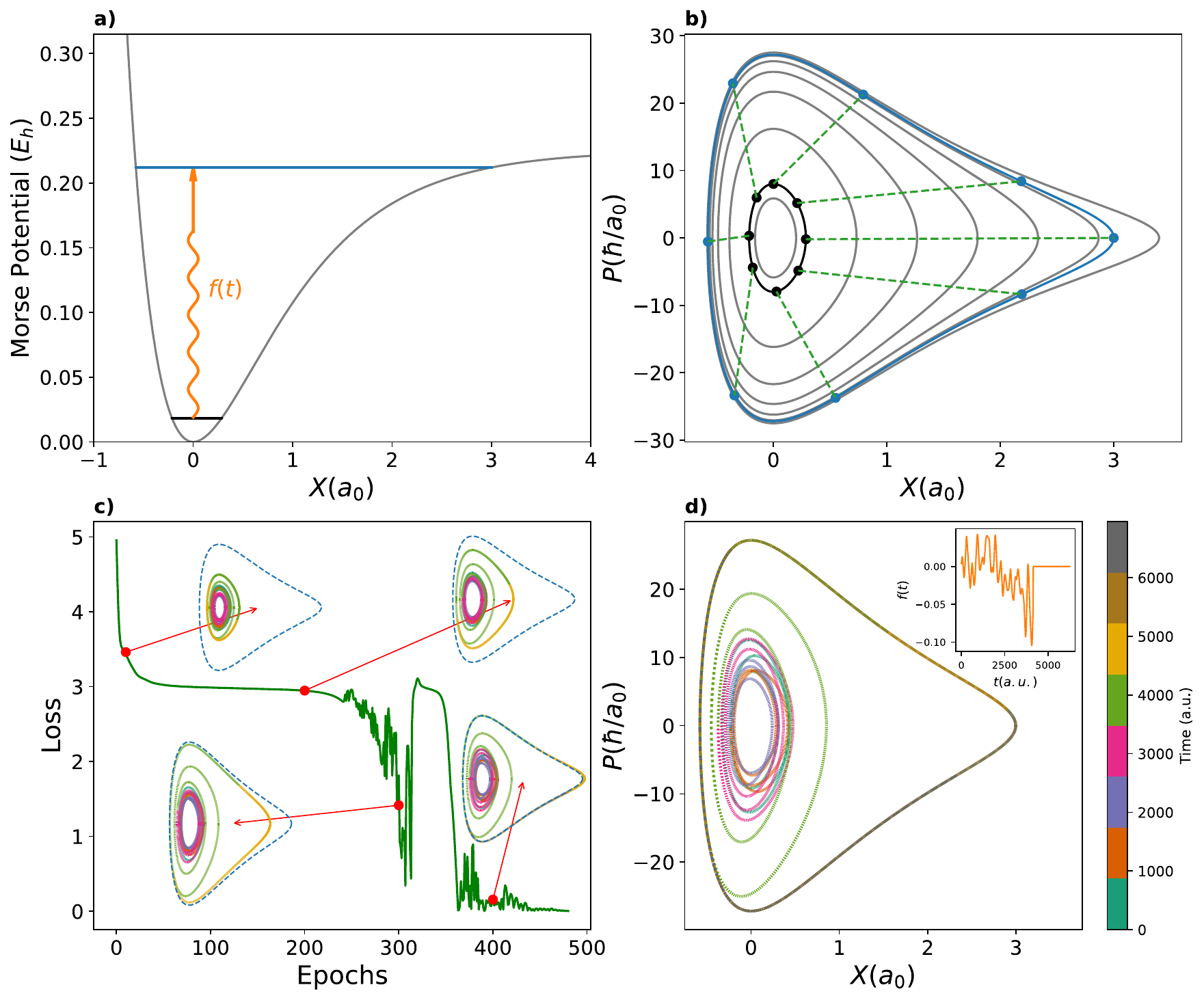}  
    \caption{
(a) Morse potential $V(X)$ with two representative trajectories at energies 
$E_1$ (black) and $E_2$ (blue), subject to a time-dependent driving protocol $f(t)$ (orange). 
(b) Phase-space orbits $(X, P)$ for several energy levels (grey), highlighting the 
source orbit (black) and target orbit (blue); Dashed green lines connect pairs of sampled points, one from each orbit, that are matched under the optimal transport plan. 
(c) Monte Carlo sliced 2-Wasserstein loss
$\widehat{\mathcal{SW}}_2$ as a function of training epoch. The red markers indicate selected snapshots, with insets showing the evolution of the learned phase-space trajectory (colored by time, with $t_c \simeq 4143$) toward the target orbit (blue dashed). 
(d) Final learned trajectory in phase space $(X, P)$, colored by time, overlaid with 
the target distribution (blue dashed); inset shows the optimized driving protocol $f(t)$.
}
    \label{fig:figure_1}
\end{figure*}

This system can be written in Hamiltonian form by taking the position $X$ and defining the momentum $P = m\dot{X}$, 
so that the state of the system at any instant is a point $(X, P)$ in phase space and 
the equations of motion become
\begin{align}
    \dot{X} = \frac{P}{m}, \qquad
    \dot{P} = -\frac{\partial U}{\partial X},
    \label{eq:morse_hamiltonian}
\end{align}
with conserved energy $H(X,P) = P^2/2m + U(X)$. $X, P$ and energy have atomic units $a_0, \hbar/a_0$ and $E_h$ respectively.

As an example, consider the hydrogen fluoride (HF) molecule \cite{gray1983classical, dardi1982classical} with reduced mass $m = 1744.8~m_e$ and potential parameters 
$D=0.22509~E_h$ and $\alpha=1.1741~a_0^{-1}$. 
The Morse potential and its associated phase space orbits are shown in Figure~\ref{fig:figure_1} a and b. 
Since the system is conservative, trajectories lie on one-dimensional curves in the $(X, P)$ plane at fixed energy (or $H$).  For energies less than the dissociation energy, $D$, it is instructive to employ an alternative set of
canonically conjugate variables, namely the action-angle variables \cite{Goldstein2001}.  Each orbit is then labeled by its action $J$
\cite{gray1983classical,Rankin1971}, and by an angle $\theta \in [0, 2\pi)$ that gives the
position along the orbit and advances uniformly in time,
$\dot{\theta} = \omega(J) = \partial H / \partial J$. For the Morse
oscillator,
\begin{align}
    H &= \omega_0 \left(J + \tfrac{1}{2}\right)
         - \frac{\omega_0^2}{4D}\left(J + \tfrac{1}{2}\right)^2, \\
    J &= \frac{\sqrt{8 m D}}{2\alpha}\left(1 - \sqrt{1 - H/D}\right) - \frac{1}{2},
    \label{eq:J}
\end{align}
and
\begin{equation}
    \dot{\theta} = \omega(J) = \omega_0 - \frac{\omega_0^2}{2D}\left(J + \tfrac{1}{2}\right)
\end{equation}
where $\omega_0 = \alpha\sqrt{2D/m}$. In these action-angle coordinates, every orbit becomes a horizontal 
line at fixed $J$. For energies above the dissociation energy, $D$, the action-angle transformation is not defined.

Our goal is to find a protocol $f(t)$ that excites the system from an initial state on a low-energy orbit (black) to a target high-energy orbit (blue) (Figure \ref{fig:figure_1}). 
Inspired by the Poincar\'{e} surface of section method, we characterize each orbit by the discrete set of states sampled at $n = 4000$ equally spaced times across one full period of the orbit after the cutoff time $t_c$. The period $T$  is determined from the energy of the system at the cutoff time $t_c$. While the choice of samples $n$ and the sampling interval $\Delta t$ is arbitrary for the undriven oscillator, whose orbits are continuous closed curves in the $(X, P)$ plane, this characterization becomes physically meaningful in the periodically driven case.  Thus, the set of states can be defined as 
\begin{align}
   \widetilde{X}
   = \{(X(t_k),\, P(t_k))\}_{k=1}^{n}  
\end{align}
where $t_k = t_c + k\Delta t$ and $n\Delta t = T$.

The target set of states $\widetilde{X}_\mathrm{target}$ is obtained by simulating the unforced system (Equation \ref{eq:morse_undriven_unforced})
with the initial condition $(X, P)_{t=0} = (3, 0)$ lying on the high-energy orbit (blue) and sampling $n$ equally spaced states over one full period.

To steer the system between orbits, we introduce a forcing protocol $f(t)$,
\begin{align}
    m\ddot{X} = -\frac{\partial U}{\partial X} +  B (X)f(t),
    \label{eq:morse_forced}
\end{align}
with $B(X)=1$. The optimization problem is then
\begin{align}
    \min_{a_0,\, a_i,\, \omega_i,\, \theta_i} \quad & 
    \widehat{\mathcal{SW}}_2\!\left(\widetilde{X}(f),\widetilde{X}_\mathrm{target}\right) 
    \label{eq:opt_morse} \\
    \textrm{s.t.} \quad & m\ddot{X} = -\frac{\partial U}{\partial X} +  f(t),\quad 0\le t\le t_c+T,\nonumber\\
    & X(0)=0,\quad P(0)=8. \nonumber
\end{align}

where $\widetilde{X}(f)$ denotes the set of states obtained by simulating 
Equation~\ref{eq:morse_forced} under the protocol $f(t)$. 


Note that the sliced Wasserstein distance in Equation \ref{eq:opt_morse} is a metric on $\widetilde{X}$ which is the space of positions and momenta of a collection of states. Because position and momentum have different units and scales, the relative weighting of position versus momentum in the transport cost is a modeling choice. Here, we fix the mass at $m = 1744.8\,m_e$ and measure position and time in atomic units (a.u.).

The symplectic velocity-Verlet integrator \cite{1982JChPh..76..637S} is used to simulate Equation \ref{eq:morse_forced}. The system evolves under the forcing protocol $f(t)$ with constant time step $\Delta t=0.345$ a.u. until the cutoff time $t_c = 4143.3225$ a.u. (3 periods of the target orbit). The unforced system is then propagated for one period $T$ of its resulting orbit, computed from the final energy at $t_c$, taking $4000$ evenly spaced time steps along the orbit. In the case of the Morse oscillator, those periods are known analytically ($T = \frac{2 \pi}{\omega(J)}$). Alternatively, they can be numerically extracted from successive phase-space crossings. 

The sliced Wasserstein loss is evaluated on these $n=4000$ phase-space samples with a fixed set of $1024$ random projections. The protocol is optimized via automatic differentiation using PyTorch \cite{paszke2019pytorch} and POT \cite{flamary2021pot} using the Adam optimizer \cite{kingma2014adam} with an initial learning rate of $5\cdot 10^{-3}$ (with cosine annealing to $10^{-7}$).  We run $200$ independent random initializations of $f(t)$ in parallel for $500$ epochs. This allows us to obtain a forcing protocol $f(t)$ with sliced 2-Wasserstein loss of $2.593\cdot 10^{-3}$.

Figure~\ref{fig:figure_1}(c) shows the reduction of the sliced 2-Wasserstein loss during optimization. The resulting protocol steers the system toward the target orbit, with close agreement between the post-forcing trajectory and the target distribution, Figure~\ref{fig:figure_1}(d).

\section{Driven Morse oscillator}

We now focus on the case of the periodically driven Morse oscillator \cite{dardi1982classical},

\begin{align}
\quad& m\ddot{X} = -\frac{\partial U}{\partial X} + \epsilon \cos(\Omega t)~~~.
\label{eq:morse_driven}
\end{align}

\noindent We employ the same HF reduced mass and Morse potential parameters as the undriven case above and set
$\epsilon=0.00165$ a.u. and  $\Omega = 0.01807$ a.u. which corresponds to the example in
\cite{gray1983classical}.
This system serves as a classical model for a non-rotating diatomic molecule interacting with an intense laser field, with $X$ being the internuclear displacement relative to equilibrium and the periodic drive representing the laser field \cite{dardi1982classical}. 

Unlike the undriven system discussed in the previous section, where trajectories form one-dimensional curves in  phase space, the driven system can exhibit a much richer dynamical landscape. Depending on initial conditions and drive parameters, some trajectories may remain bounded but exhibit resonances, others can exhibit chaos confined to certain
regions of phase space, and others can be chaotic over larger regions and also eventually dissociate \cite{PhysRevA.37.796}.  This rich but easily visualizable dynamics makes
this system a quintessential model for chaotic dynamics.  It is interesting to note that such a driven system has recently been studied in the context of diatomic molecules in optical cavities \cite{Mondal2022}. 

Since the driving protocol is periodic with period $T = 2\pi/\Omega = 347.7$ a.u., the system possesses a discrete time-translation symmetry  and there exists a time-independent Poincar\'{e} map that advances the system by one driving period $T$ \cite{gray1983classical}. The stroboscopic dynamics of the system is therefore completely
 captured by this map and represented  by the sequence of phase space states sampled once per driving period $T$,

\begin{align}
    \widetilde{X} = \{(X(t_k),\, P(t_k))\}_{k=1}^{n}, 
    \qquad t_k = t_0 + kT,
\end{align}
rather than by the full continuous trajectory. Figure~\ref{fig:appendix_1} in Appendix B displays a continuous orbit of the driven oscillator alongside its Poincar\'{e} section, making explicit how stroboscopic sampling reduces the flow on a two-dimensional torus to a closed curve in the $(X, P)$ plane.


 \begin{figure*}[t]
\centering
\includegraphics[width=\textwidth]{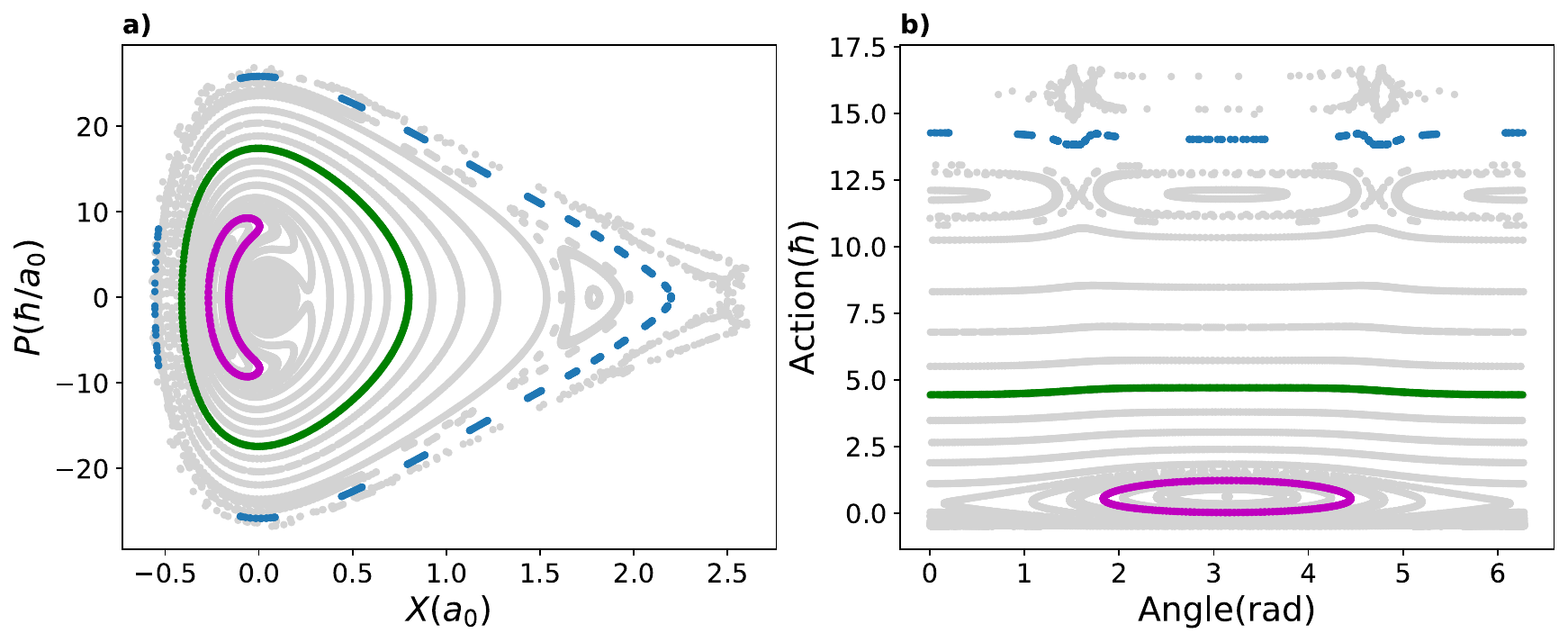}  
    \caption{
Phase-space structure of the driven Morse oscillator. (a) Trajectories in  phase space (X, P) sampled once per driving period for a range of initial conditions (grey). Three representative trajectories are highlighted: starting from ($X = 0, P = 8$ a.u.) (magenta), ($X = 0.8$ a.u., $P = 0$)  (green), and ($X = 2.2$ a.u., $P = 0$)  (blue). (b) The same trajectories mapped to action-angle coordinates. 
}
    \label{fig:desired_dist}
\end{figure*}

\begin{figure}
\centering
\includegraphics[width=\linewidth]{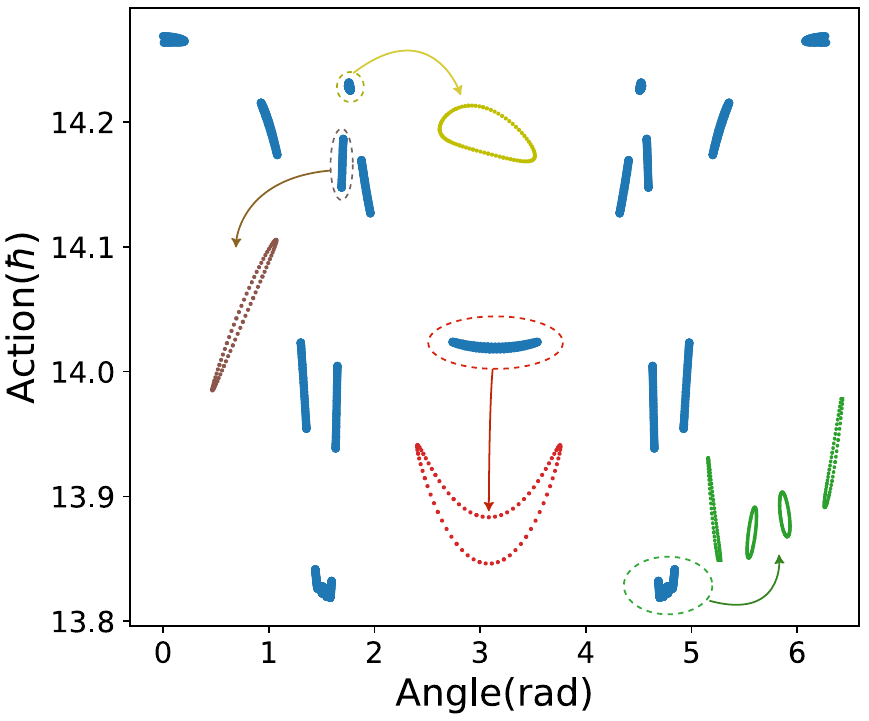}  
    \caption{ Phase-space trajectory of the driven Morse oscillator corresponding to the initial condition (X=2.2 a.u., P = 0) in action-angle coordinates. It lies within a region rich with fine-scale complexity and is a very high-order nonlinear resonance with nearby layers of chaos. }
    \label{fig:islands}
\end{figure}

\begin{figure*}[t]
\centering
\includegraphics[width=\textwidth]{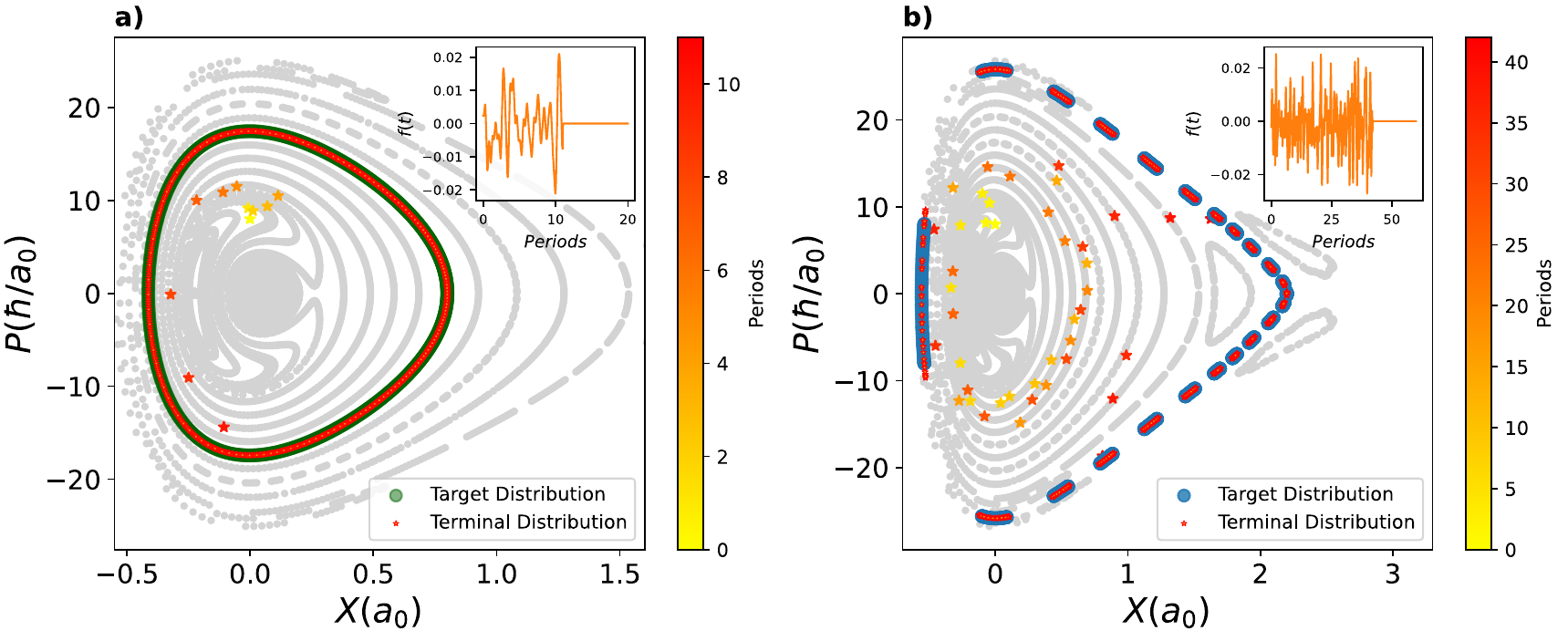}
\caption{
Phase-space trajectories $(X, P)$ of the driven Morse oscillator under optimal control, for two target distributions displayed as stars. The target distributions correspond to the driven Morse oscillator initialized at \textbf{(a)} ($X=0.8 ~\mathrm{a.u.}, ~P=0$) (green circles) and \textbf{(b)} ($X=2.2~ \mathrm{a.u.},~ P=0$) (blue circles). Additional initial conditions also shown in lightgrey (see Figure~\ref{fig:desired_dist}). Stars are colored by period index, with the colormap saturating after 11 and 42 periods for cases \textbf{(a)} and \textbf{(b)} respectively, at which point the forcing is switched off. The subsequent 1000 terminal periods are shown in orange. Case \textbf{(b)}  is significantly harder, requiring the trajectory to traverse chaotic regions of phase space, resulting in only approximate overlap with the target and pronounced sensitivity to perturbations. Insets show the optimized driving protocol $f(t)$.
}
   \label{fig:driven2}
\end{figure*}

Figure~\ref{fig:desired_dist} displays the Poincar\'{e} maps for a range of initial conditions in both $(X,
P)$ and action-angle coordinates $(\theta,
J)$. Since the 
system is no longer conservative under the periodic drive, the action $J$ is not 
constant and trajectories in action-angle coordinates are no longer horizontal lines. Instead, the drive induces transitions between orbits of different $J$. Regular and bound trajectories can still exist and are defined by continuous curves on the surfaces of section. These regular motions include resonances between the diatomic vibration and the driving field that are represented by one or more closed curves with a given trajectory gradually
filling out the curve(s). Chaotic motion can exist in layers surrounding these resonances.  In time, some
trajectories can also dissociate, although that is not our focus here.

 We consider the three particular trajectories shown in Figure \ref{fig:desired_dist} corresponding to the initial conditions (in $\mathrm{a.u.}$): $(X, P)_{t=0} \in \{(0,\, 8),\, (0.8,\, 0),\,  (2.2,\, 0)\}$, with two  transitions targeted: $(0, 8)\rightarrow (0.8, 0)$ and  $(0, 8)\rightarrow (2.2, 0)$. The latter case is 
significantly more challenging since the target orbit, while regular, corresponds to a very high-order nonlinear resonance, with layers of chaos close to it. This coexistence of order and chaos at fine scales is a characteristic of the 
near-integrable regime. Correspondingly, it lies in a region of phase space (See Figure \ref{fig:islands}) beyond a broad chaotic region visible in Figure~\ref{fig:desired_dist}, and any viable protocol must navigate the system through this region without losing control of the trajectory. 

To steer between orbits, we solve the optimization problem 
\begin{alignat}{2}
    \min_{a_0,\, a_i,\, \omega_i,\, \theta_i} \quad & 
    \widehat{\mathcal{SW}}_2\!\left(\mathcal{T}(\widetilde{X}(f)),\mathcal{T}(\widetilde{X}_\mathrm{target})\right) 
    \label{eq:opt_morse_driven} \\
    \textrm{s.t.} \quad & m\ddot{X} = -\frac{\partial U}{\partial X} + \epsilon \cos(\Omega t) + f(t), \label{eq:diff_morse_driven}\\   &     \phantom{m\ddot{X} = -\frac{\partial U}{\partial X}\; - }0\le t\le t_{\text{final}},\nonumber \\
    & X(0)=0,\quad P(0)=8~\mathrm{a.u.} \nonumber
\end{alignat}

 where $\mathcal{T}$ is the transformation from $(X,P)$ space to action-angle coordinates. As with Equation~\ref{eq:opt_morse}, this metric depends on the choice of mass and time scales, which set the relative weighting of angle and action. 
 
 Computing the loss in action-angle coordinates rather than $(X,P)$ provides a geometrically meaningful measure of distance between orbits and yields protocols with substantially lower losses. The absolute value of the loss depends on the choice of coordinates and units, so loss values in different coordinate systems are not directly comparable. We therefore evaluated protocols trained in both coordinate systems with both metrics. Protocols optimized in action-angle coordinates were better in both metrics. For the first transition, the best protocol trained in action-angle coordinates reduced the $(X,P)$ loss by a factor of 1.8 and the action-angle loss by a factor of 13 relative to the best $(X,P)$-trained protocol. For the second transition, the corresponding reductions were factors of 2.1 and 1.8. We attribute this to the geometry of the two representations. In action-angle variables, each orbit of the unperturbed system is a line of constant action, and stroboscopic samples are spread uniformly in angle, so the Wasserstein distance between two orbits reduces essentially to their difference in action. In $(X,P)$, the same distance also depends on the shape of the orbits, on the non-uniform distribution of samples along them, and on the arbitrary relative weighting of position and momentum, which makes the loss landscape less directly related to the transition being sought. The action-angle variables developed to describe semiclassical systems thus appear to provide a distance between orbits that is well suited to optimization.

 The Candy-Rozmus integrator \cite{candy1991symplectic} is used to simulate Equation \ref{eq:diff_morse_driven} under the forcing protocol $f(t)$ with constant time step $\Delta t=0.695~\mathrm{a.u.} $  At $t =  n_\text{periods}~T$ , the protocol $f(t)$ is turned off and the unforced system is simulated for $1000$ more periods to obtain $1001 ~ \widetilde{X}$ samples from  $t =  n_\text{periods}~T$ to  $t =  (n_\text{periods}+1000)~T$. The sliced Wasserstein loss,  using  a fixed set of $628$ random projections, is evaluated on these $1001$ samples after transforming them into action-angle space. The protocol is optimized via automatic differentiation using PyTorch \cite{paszke2019pytorch} and POT \cite{flamary2021pot} using the Adam optimizer \cite{kingma2014adam} with an initial learning rate of $1\cdot 10^{-3}$ (with cosine annealing to $10^{-7}$). We run $200$ independent random initializations of $f(t)$ in parallel for $300$ epochs.

Figure~\ref{fig:driven2} shows the resulting protocols and trajectories. For the first transition, $(0, 8 ~\mathrm{a.u.})\rightarrow (0.8~\mathrm{a.u.}, 0)$ , the best protocol acts for only 11 drive periods ($n_\text{periods} = 11$) and reaches a sliced 2-Wasserstein loss of $2.17\cdot 10^{-3}$. Protocols of very different durations, optimized starting from different initializations, reach comparable losses, indicating that this transition does not require finely tuned timing.

The second transition is harder. The best protocol needs 42 periods to reach a loss of $4.3\cdot 10^{-2}$, about 20 times higher than the best loss obtained for the first transition. The target orbit lies within a chaotic region of phase space, and the final distribution is extremely sensitive to the protocol. Merely rounding the weights of the protocol from double to single precision changes the loss from $4.3\cdot 10^{-2}$ to $2.5\cdot 10^{-2}$. 
For the same reason, an accurate symplectic integrator such as the fourth-order Candy--Rozmus scheme \cite{candy1991symplectic} is essential, since each loss evaluation and corresponding gradients, follows the trajectory through this chaotic region for more than 1000 drive periods (42 driven and 1000 free). The coefficients of both protocols are listed in Appendix A and are available in our GitHub repository.

These results demonstrate that our approach can steer a driven system between time-periodic orbits, even in the presence of chaotic regions of phase space.

\section{Extension to dissipative systems}
As we will now show, the framework developed above is not limited to Hamiltonian dynamics and can be naturally extended  to dissipative systems of the form
\begin{align}
\quad& m\ddot{X} = -\frac{\partial U}{\partial X}  +  B(X)f(t) - m\gamma \dot{X} 
\end{align}
where $\gamma > 0$ is a damping rate and $B(X)$ encodes the coupling between the system and the external protocol.

As a concrete and experimentally relevant example, we consider the light-induced stabilization of a symmetric phase in Bismuth by impulsive Raman scattering. Coherent phonons in Bismuth can be optically controlled with sequences of pulses \cite{hase1996optical}, and Agrawal et al.~\cite{Agrawal2025} recently used a genetic algorithm to discover a protocol that stabilizes the symmetric phase. We first consider this protocol. The specific equation of motion is 
\begin{align}
\quad& m\ddot{X} = -\frac{\partial U}{\partial X}  -\frac{\partial \chi}{\partial X} \,F(t)^2\ - m \gamma \dot{X},
\label{eq:sraddha}
\end{align}
where $X$ is the atomic displacement along the $A_g$ coordinate
(in \r{A}ngstr\"om), $m = 208.98\,\mathrm{amu}$ is the Bismuth atomic mass and $t$ is time in $\mathrm{ps}$. $U(X)$ is the ground-state potential energy along $X$ obtained from density functional theory with units $\varepsilon_0 = \mathrm{amu} \cdot \mathrm{\r{A}}^2/\mathrm{ps}^2 = 0.10366$ meV. $\chi(X)$ is the polarizability
(in $\mathrm{\r{A}}^3$) obtained from time-dependent density functional theory, $F(t)$ the electric-field envelope of the driving pulse (with units $\sqrt{\mathrm{amu}/\mathrm{\r{A}}}/\mathrm{ps}$)  and $\gamma \approx 0.32\,\mathrm{ps^{-1}}$
an empirical damping rate reflecting phonon interactions.

The double-well structure of $U(X)$ admits two stable equilibria separated by a barrier, with the target consisting in an orbit spanning both wells symmetrically. In Agrawal et al.,\cite{Agrawal2025} a  genetic algorithm was employed to search for an optimal driving protocol, with acceptance determined by symmetry of an orbit around the $X=0$ coordinate. While successful in this case, sampling-based approaches such as genetic algorithms have drawbacks: Valid protocols get missed if the constraints on acceptable protocols are too tight. If the constraints are too loose, many non-ideal protocols would be accepted without a clear way to improve on them. Neuroevolutionary searches approximate gradient descent in the limit of small mutations \cite{Whitelam2021}. However, when the dynamics are differentiable, the gradient can instead be computed exactly.


 Our gradient-based optimization framework allows us to match and improve the optimized protocols of reference \cite{Agrawal2025} by 
replacing the binary accept/reject step with the sliced Wasserstein distance as a continuous and differentiable measure of how closely the simulated trajectory matches the target distribution.

We define the target distribution $\widetilde{X}_\mathrm{target} = \{(X(t_k),\, \dot{X}(t_k))\}$ as the phase-space states taken directly from the reference trajectory of Agrawal et al.\  \cite{Agrawal2025} over the terminal window   $t_0 = 6.36236236\,\mathrm{ps}$ to $t_{\text{final}}=7\,\mathrm{ps}$, where the system  exhibits sustained double-well oscillations. The sampling times $t_k$ are 92 equally spaced time points between  $t_0$  and  $t_{\text{final}}$ , defined as 
\[ t_k = t_0 + k \cdot (7/999) ~\mathrm{ps}, \quad k = 0 , \hdots, 91.\]
This window excludes the initial transient and captures only the later oscillatory behavior. The system is initialized at rest at the potential minimum, $X(0) = x_\mathrm{min} = -0.236868\,\mathrm{\AA}$ and
$\dot{X}(0) = 0$.

\begin{figure}[t!]
    \centering 
\includegraphics[width=\linewidth]{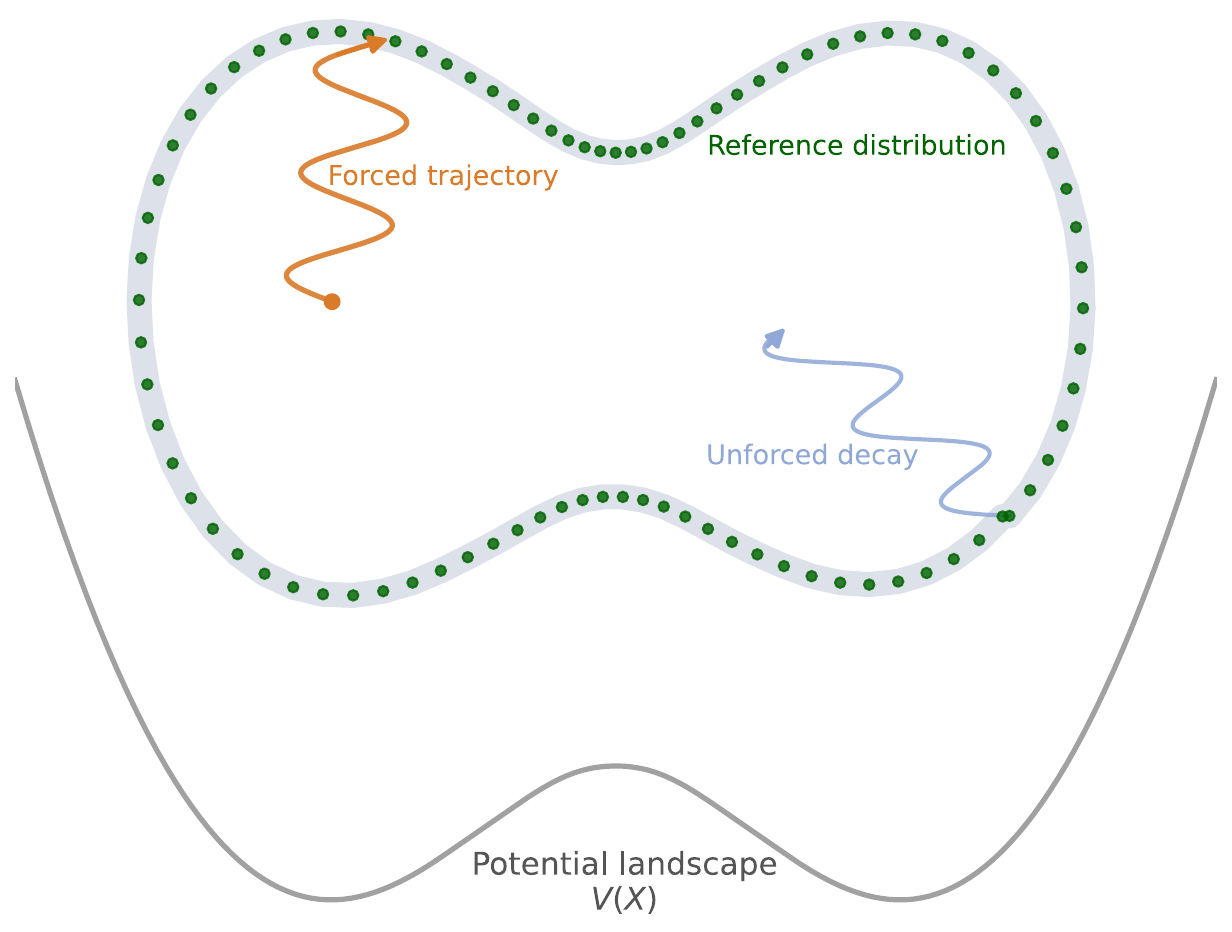}
    \caption{ 
An illustration of our objective: the search for a protocol that excites the system from the potential minimum on the left such that it matches a reference trajectory of the Bismuth phonon system during a specific time interval. The associated potential landscape is shown alongside. The reference trajectory is taken from Agrawal et al. where it was obtained using a genetic algorithm approach. Once the protocol is turned off, the system decays without the energy needed to combat the dissipation.  }
    \label{fig:illustration_raman}
\end{figure}

\begin{figure}[ht!]
    \centering 
\includegraphics[width=\linewidth]{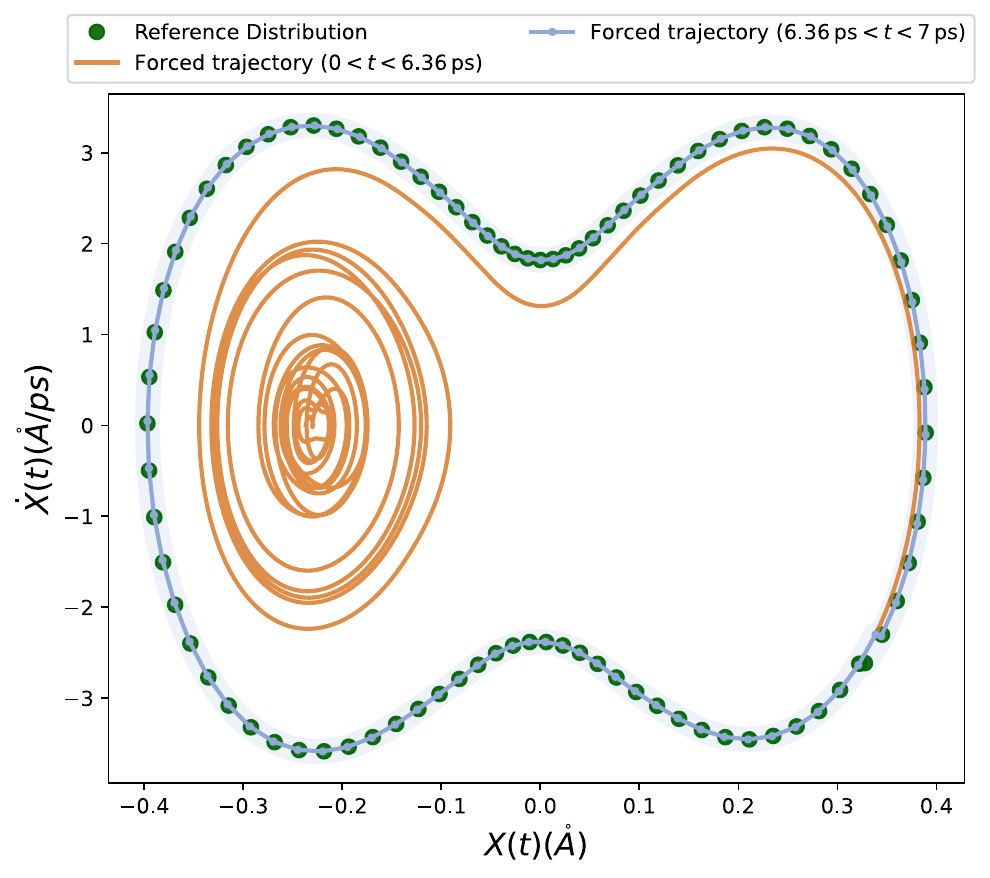}
    \caption{ 
The trajectory resulting from the solution protocol obtained by optimizing Equation \ref{eq:opt_dissipation}. It matches the reference trajectory, taken from Agrawal et al., during the chosen time frame ($t_0< t < t_{\text{final}}$)}
    \label{fig:sradda_reference}
\end{figure}


This defines the optimization problem as
\begin{align}
    \min_{a_0,\, a_i,\, \omega_i,\, \theta_i} \quad & 
    \widehat{\mathcal{SW}}_2\!\left(\widetilde{X}(F),\,\widetilde{X}_\mathrm{target}\right) 
    \label{eq:opt_dissipation} \\
    \textrm{s.t.} \quad& m\ddot{X} = -\frac{\partial U}{\partial X}  
    -\frac{\partial \chi}{\partial X}\,F(t)^2 - m\gamma \dot{X}, \nonumber\\
    & \phantom{m\ddot{X} = -\frac{\partial U}{\partial X}\; - m\gamma \dot{X}} 0\le t\le t_{\text{final}},\nonumber\\
    & X(0)=x_\mathrm{min},\quad \dot{X}(0)=0. \nonumber
\end{align}
where $\widetilde{X}(F) = \{(X(t_k),\,  \dot{X}(t_k))\}_{k=1}^{n}$ with $t_0 \le t_k \le t_{\text{final}}$ is the set of phase-space states obtained 
by simulating Equation~\ref{eq:sraddha} under the protocol
\begin{equation}
    F(t) =
    \begin{cases}
        a_0 + \sum_{i=1}^N a_i \sin(\omega_i t + \theta_i) & \text{if } t < 7 ps, \\
        0 & \text{if } t \geq 7 ps. \nonumber
    \end{cases}
\end{equation}

Equation~\ref{eq:sraddha} is integrated from $0$ to $7\,\mathrm{ps}$ using a fixed-step fourth-order Runge--Kutta scheme with $\Delta t = 7/2997\,\mathrm{ps}$. Because $t_k - t_{k-1} = 3\Delta t$ and $t_0 = 2724\,\Delta t$, every sampling time lies on the integration grid. Thus, $\widetilde{X}(F)$ is obtained directly from the numerical solution without interpolation. The sliced Wasserstein distance in Equation \ref{eq:opt_dissipation}, using  a fixed set of $1008$ random projections, is then minimized directly against the reference distribution via automatic differentiation using PyTorch \cite{paszke2019pytorch} and POT \cite{flamary2021pot} with the Adam optimizer \cite{kingma2014adam} and an initial learning rate of $5\cdot 10^{-5}$.

A 50-mode protocol with a sliced Wasserstein distance of $4.4\cdot 10^{-3}$ is obtained after multiple rounds of optimization, each run using up to 200 parallel initializations including warm starts from the previous round. The trajectory resulting from this protocol is displayed in Figure \ref{fig:sradda_reference} where we can see that it visually matches the desired terminal reference trajectory from Agrawal et al. \cite{Agrawal2025}

The continuity of the loss function in Equation \ref{eq:opt_dissipation} opens up the possibility of refining and improving discovered solutions, like the one above, using gradient descent, rather than discarding it in favor of a new search. It also allows for real-world experimental constraints such as upper bounds in frequency and field-fluence to be incorporated directly into the optimization framework as soft penalty terms.

To promote experimentally feasible pulses, we penalize the integrated field
intensity, which serves as a fluence-like proxy for the control-resource cost,
\begin{align}
\mathcal{J}_{\mathrm{fluence}} =
\int_0^{t_c} |F(t)|^2\,dt,
\end{align}
with units of $\mathrm{amu}/(\text{\AA} \cdot\mathrm{ps})$. We can  modify the solution found in Figure \ref{fig:sradda_reference} to find more efficient protocols that still produce the desired state transition: To this end, we add a second term in the loss function that imposes a smooth field-fluence penalty of the protocol.
\begin{align}
 \min_{a_0,\, a_i,\, \omega_i,\, \theta_i} \quad & 
    \widehat{\mathcal{SW}}_2\!\left(\widetilde{X}(F),\widetilde{X}_\mathrm{target}\right)  + \lambda_1 \underbrace{ \int_0^{t_c} |F(t)|^2dt}_{\text{Fluence cost}}  \label{eq:opt_energy}
\end{align}


Our approach can also take into account other experimental constraints such as the complexity of the solution: The solution to Equation \ref{eq:opt_dissipation} that generated the trajectory seen in Figure \ref{fig:sradda_reference}  utilized a protocol with 50 Fourier modes. In practical implementations, each mode in $F(t)$ can correspond to a laser that must be synchronized. A solution with sparse Fourier representation is both easier to implement and more physically interpretable, potentially revealing which frequencies are essential to driving the system between wells.

\begin{figure}[ht!]
    \centering 
\includegraphics[width=\linewidth]{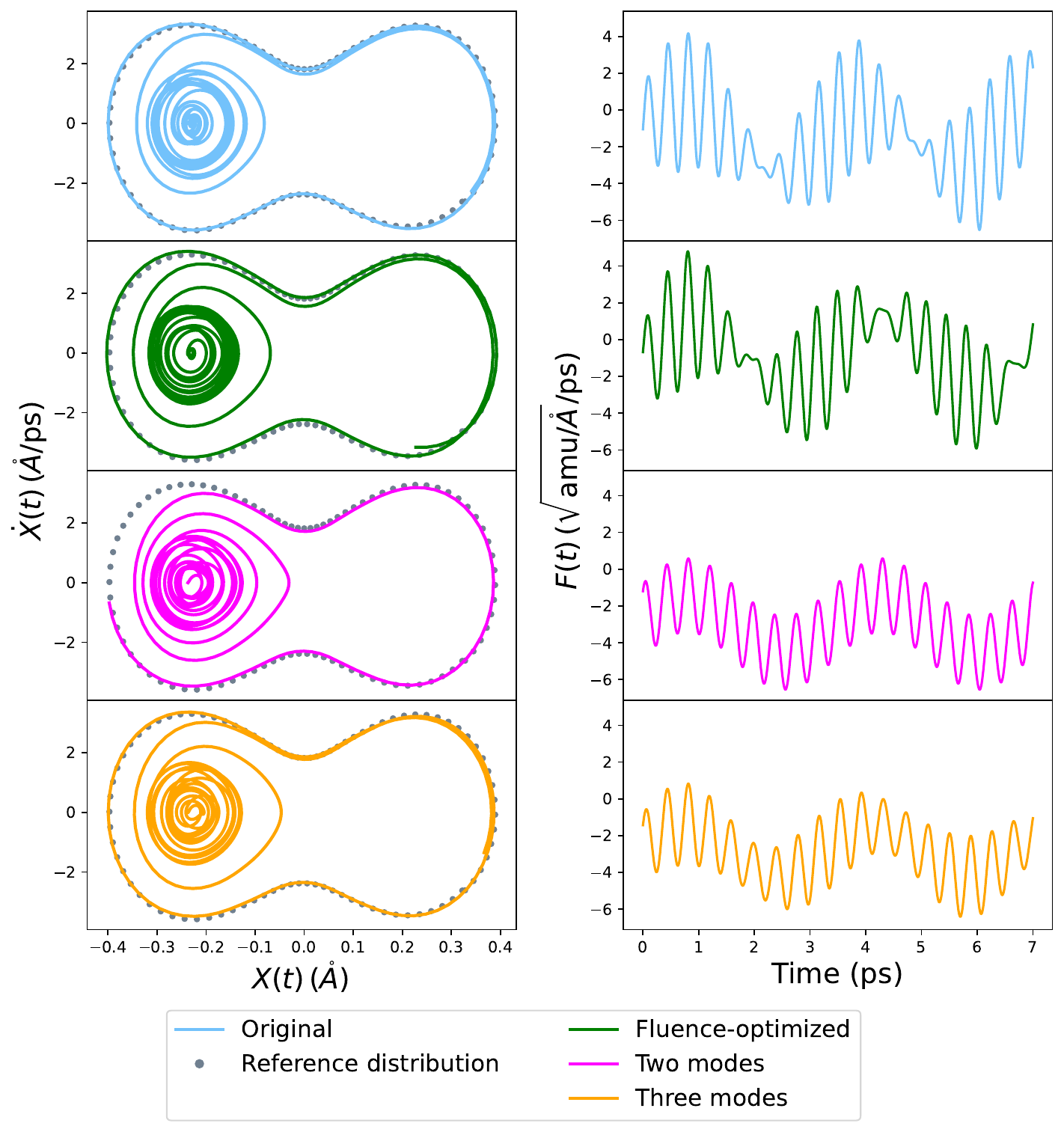}
    \caption{ 
Phase-space trajectories (left) and driving protocols (right) for the Bismuth phonon system. The reference distribution is shown as grey dots in all left panels. In the top row, the trajectory from Figure \ref{fig:sradda_reference} and the corresponding protocol are shown in blue. On the second row, the green curves show the trajectory and corresponding protocol obtained by optimizing Equation \ref{eq:opt_sparsity} 
The green protocol reproduces the double-well oscillations of the reference at a significantly reduced fluence of 39.4  $\mathrm{amu}/(\text{\AA} \cdot\mathrm{ps})$  vs 51.9  $\mathrm{amu}/(\text{\AA} \cdot\mathrm{ps})$  of the original blue protocol. The third and fourth row show phase-space trajectories and their associated protocols obtained by optimizing Equation \ref{eq:opt_sparsity} with $\lambda_1 =0$, thus only incorporating the sparsity penalty. While the original blue protocol uses 50 Fourier modes, the magenta protocol in the third row only uses 2 modes and the orange protocol in the bottom row uses 3 modes.
}
    \label{fig:energy_sparsity}
\end{figure}

To encourage sparsity, we can add an $L_1$ penalty \cite{tibshirani1996regression} on the Fourier amplitudes as part of the following optimization problem:
\begin{align}
 \min_{a_0,\, a_i,\, \omega_i,\, \theta_i} \quad  
    &\widehat{\mathcal{SW}}_2\!\left(\widetilde{X}(F),\widetilde{X}_\mathrm{target}\right)  + \lambda_1 \underbrace{ \int_0^{t_c} |F(t)|^2dt}_{\text{Fluence cost}} \nonumber\\ & + \lambda_2 \underbrace{ \sum_k |a_k|}_{\text{Sparsity cost}} \label{eq:opt_sparsity} 
\end{align}
 The original solution shown in Figure \ref{fig:sradda_reference} and displayed in the top row of Figure \ref{fig:energy_sparsity} uses 51.8709 $\mathrm{amu}/(\text{\AA} \cdot\mathrm{ps})$ of $\mathcal{J}_{\mathrm{fluence}}$.  Refinement of this protocol through the optimization of Equation \ref{eq:opt_sparsity} allows us to obtain a 10-mode protocol with a substantial reduction in fluence  $\mathcal{J} = 39.38~\mathrm{amu}/(\text{\AA}\cdot\mathrm{ps})$. This protocol is shown in green in the second row  of Figure \ref{fig:energy_sparsity} and achieves a sliced Wasserstein distance of $1.1\cdot 10^{-2}$ 
 with respect to
 the reference terminal distribution. 
 
 The trajectory is integrated with the adaptive Dormand--Prince scheme \cite{dormand1980family} in Pytorch's \cite{paszke2019pytorch} torchdiffeq package \cite{torchdiffeq} (relative and absolute tolerances $10^{-7}$ and $10^{-9}$). After  warm-starting from the 200 initializations using the  original protocol combined with a small random perturbation, the Adam optimizer with a constant learning rate of $5\cdot 10^{-4}$ is used in two rounds of optimization. The first round minimizes the loss in Equation \ref{eq:opt_sparsity}  with $\lambda_1 =  {10^{-2}}$ and $\lambda_2 = 2\cdot {10^{-2}}$ for 200 epochs. The second round uses $\lambda_1 =  {10^{-2}}$ and $\lambda_2 = 6\cdot {10^{-2}}$ for 3000 epochs. Terms with $|a_k| < 10^{-3}$ are then manually set to zero  resulting in the 10-mode protocol.

Remarkably, a sparser protocol is obtained by optimizing Equation~\ref{eq:opt_sparsity} with $\lambda_1 = 0$, thus penalizing only the $L_1$ norm of the mode amplitudes, with no fluence term. Starting from the 10-mode protocol after the first round of fluence optimization described above, a first round with $\lambda_2 =  10^{-1}$ drives six of the ten amplitudes below $10^{-3}$. These terms are removed, and a remaining mode whose frequency is close to zero is absorbed into the constant offset, leaving three oscillating modes. These three modes are then re-optimized with the same objective, giving the three-mode protocol shown in orange in the bottom row of Figure~\ref{fig:energy_sparsity}. It achieves a sliced Wasserstein distance of $8.2\cdot 10^{-3}$ with respect to the reference terminal distribution, at a fluence of $\mathcal{J} = 73.7~\mathrm{amu}/(\text{\AA}\cdot\mathrm{ps})$. Both rounds use the same integrator as the fluence-optimized protocol, the Adam optimizer with a constant learning rate of $5\cdot 10^{-4}$, and 3000 epochs, each run as 200 independent jobs initialized along with random perturbations. 

Using this approach, we find that a protocol with only three modes is sufficient to produce the desired dynamics. Since there are only three modes, it is easy to write out the protocol below. 

\begin{align}
F(t) = & 1.434\sin(1.8571\,t + 0.1743) \nonumber \\
       & + 1.792\sin(16.119\,t + 0.9295) \nonumber \\
       & + 0.4364\sin(18.572\,t - 0.7866) - 2.8083 \label{eq:sparse_1}
\end{align} 
with $t$ in $\mathrm{ps}$ and $F$ in $\sqrt{\mathrm{amu}/\text{\AA}}/\mathrm{ps}$.

The amplitude of the third mode in the three-mode protocol is weaker than the other two. We can obtain a two-mode protocol by removing the third and re-optimizing Equation~\ref{eq:opt_sparsity} with a weaker sparsity penalty, $\lambda_2 = 4\cdot 10^{-3}$ ($\lambda_1 = 0)$ for 3000 epochs with the Adam optimizer. Removing the mode initially degrades the match to the reference distribution, which the subsequent optimization largely recovers. The resulting protocol, shown in magenta in the third row of Figure~\ref{fig:energy_sparsity}, achieves a sliced Wasserstein distance of $2.0\cdot 10^{-2}$ with respect to the reference terminal distribution, at a fluence of $\mathcal{J} = 84.6~\mathrm{amu}/(\text{\AA}\cdot\mathrm{ps})$.

\begin{align}
F(t) = & 1.565\sin(1.8020\,t + 0.1369) \nonumber \\
       & + 2.0021\sin(16.223\,t + 0.9042) - 2.9823 \label{eq:sparse_2}
\end{align}

However, the associated trajectory, while close to the desired orbit, fails to complete a full loop during the desired time interval, suggesting that at least 3 modes may be  necessary to reliably drive the system between wells at fixed terminal window.

\section{Conclusions}

We have presented a mathematical framework, built on optimal transport, for deriving protocols in periodically driven and dissipative material systems. The method compares empirical distributions of phase-space
points rather than individual terminal states, using a Monte Carlo
approximation to the sliced 2-Wasserstein distance as a differentiable
objective. For periodically driven systems, stroboscopic sampling at a fixed
phase of the baseline drive provides a natural representation of target
Poincar\'{e} structures.

For the pedagogical case of the undriven Morse oscillator, the method identifies fields that transfer the system between energy-dependent regular phase-space orbits. For the periodically-driven Morse oscillator, it steers the dynamics toward selected stroboscopic target structures, including high-order resonances located near chaotic layers when applied to action-angle coordinates representation of the phase-space. Finally, for a dissipative first-principles-informed model of phase-stabilization in Bismuth, the framework reproduces a reference inter-well trajectory while permitting systematic refinement of the drive through fluence-like and spectral-sparsity penalties.

The present results demonstrate that minimization of distances between phase-space distributions can extend control beyond final-state matching to targets defined by periodic motion, resonant structures, and experimentally obtained dynamical trajectories. 

\section{Acknowledgments}
This work was supported by DOE Office of Advanced Scientific Computing Research (ASCR) Microelectronics Science Research Center Projects, BIA and Applied Mathematics program, through Competitive Portfolios Project, PIONEER: Program for Intelligent Optimization for Next-generation Experiments, Exploration, and Research; and the Scientific Discovery through Advanced Computing (SciDAC) FASTMath Institute programs under Contract DE-AC02-06CH11357.  
Work performed at the Center for Nanoscale Materials, a U.S. Department of Energy Office of Science User Facility, was supported by the U.S. DOE, Office of Basic Energy Sciences, under Contract No. DE-AC02-06CH11357.

\section*{Author Declarations}
\subsection*{Conflict of Interest}
The authors have no conflicts to declare.
\subsection*{Author contributions}
\textbf{Jithin D. George:}  Methodology, Software, Formal analysis, Investigation, Visualization, Writing -- original draft, Writing – review and editing.
\textbf{Sraddha Agrawal:}  Methodology, Software, Writing – review and editing.
\textbf{Stephen K. Gray:} Methodology, Software, Formal analysis, Writing – review and editing.
\textbf{Emil Constantinescu:} Methodology, Software, Formal analysis, Writing – review and editing, Supervision, Project administration, Funding acquisition.
\textbf{Pierre Darancet:} Conceptualization, Methodology, Formal analysis, Writing -- original draft, Writing – review and editing, Supervision, Project administration, Funding acquisition.
All authors reviewed and approved the final manuscript.

\section*{Data Availability Statement}

The data that support the findings of this study are openly available in the GitHub repository OptimProtocols at \url{https://github.com/Dirivian/OptimProtocols}. All protocols discussed in this paper, the reference distributions, and the code to reproduce all figures are available in the repository.

\appendix

\section{Protocol parameters}\label{sec:appendix_protocols}

The details of the forcing protocols discovered in this paper are given here.

\subsection{Undriven Morse Oscillator}

For the undriven Morse Oscillator, the forcing protocol is given by

\begin{equation}
f(t)=
    \begin{cases}
        a_0 + \sum_{i = 1}^N a_i \sin(\omega_i t + \theta_i) & \text{if } t < t_c \\
        0 & \text{if } t \geq t_c
    \end{cases}
\end{equation}
where the cutoff time $t_c = 4143.3225~\mathrm{a.u.}$ The following table displays the discovered parameters $a_0, a_i, \omega_i, \theta_i$. The amplitudes $a_i$ and frequencies $\omega_i$ are scaled by $\epsilon = 0.00165$~a.u. and $\Omega = 0.01807$~a.u., the amplitude and frequency of the cosine drive of the Driven Morse oscillator, to highlight the relative amplitudes and frequencies and allow for more significant digits to be displayed.

\begin{longtable}{rrrr}
\hline
$i$ & $a_i/\epsilon$ & $\omega_i/\Omega$ & $\theta_i$ (rad) \\
\hline
\endfirsthead
\hline
$i$ & $a_i/\epsilon$ & $\omega_i/\Omega$ & $\theta_i$ (rad) \\
\hline
\endhead
\hline
\endfoot
1 & 3.8266 & 0.2206 & 1.0351 \\
2 & 3.4106 & 1.2719 & 0.3036 \\
3 & 3.3688 & -0.6925 & -0.5084 \\
4 & 3.2504 & -0.0228 & -0.2316 \\
5 & -3.0800 & -0.7230 & -1.2416 \\
6 & 2.6013 & 0.0890 & -1.1697 \\
7 & -2.5254 & 1.0811 & -1.2771 \\
8 & -2.4309 & -0.0801 & 0.6552 \\
9 & 2.4111 & 0.0562 & 1.1656 \\
10 & -2.3835 & -0.5838 & 0.9995 \\
11 & 2.3035 & -1.1536 & 0.7612 \\
12 & 2.2152 & 0.0543 & 1.3514 \\
13 & -2.1769 & 0.0322 & -0.3987 \\
14 & 2.1756 & -0.2977 & 1.3604 \\
15 & 2.1273 & 1.2960 & -1.1633 \\
16 & -2.1007 & 0.8643 & 0.0844 \\
17 & -2.0864 & 0.5658 & 1.2163 \\
18 & -2.0572 & 1.0705 & -0.5441 \\
19 & 2.0562 & 0.0692 & 0.1978 \\
20 & -2.0488 & 2.0474 & 1.4130 \\
21 & 2.0427 & -0.2024 & 0.3499 \\
22 & 2.0402 & -0.0920 & -1.5763 \\
23 & -1.9577 & -0.9340 & 1.3774 \\
24 & 1.9527 & 1.1022 & 0.4932 \\
25 & -1.8160 & -0.5915 & 1.5054 \\
26 & -1.8138 & -0.6096 & 2.0805 \\
27 & 1.7583 & 0.0582 & 1.0173 \\
28 & -1.7510 & 0.6124 & -0.1619 \\
29 & -1.7246 & 0.8777 & -0.8888 \\
30 & 1.6651 & -0.1943 & -0.1920 \\
31 & 1.6461 & 0.2283 & 0.4018 \\
32 & -1.5757 & 1.0705 & -0.5054 \\
33 & -1.5013 & -0.7349 & -0.1663 \\
34 & -1.4764 & -1.8508 & 0.2872 \\
35 & -1.3890 & -0.0640 & -0.5820 \\
36 & -1.3370 & -0.4719 & -0.0554 \\
37 & 1.2929 & -0.1064 & -0.3844 \\
38 & -1.2707 & 0.1185 & -0.6261 \\
39 & -1.2651 & 1.8705 & 0.8741 \\
40 & 1.2367 & 0.0667 & 0.3804 \\
41 & 1.1131 & 1.1009 & 0.7046 \\
42 & 1.0188 & -0.1947 & -0.1197 \\
43 & -0.9135 & -2.6144 & 0.5895 \\
44 & 0.8073 & 1.2895 & -0.7901 \\
45 & -0.7717 & -1.5913 & -0.0542 \\
46 & -0.6758 & 1.3261 & 0.0716 \\
47 & -0.6157 & -2.3697 & -0.1286 \\
48 & 0.5982 & 1.5961 & -0.4230 \\
49 & -0.5253 & -1.7528 & -0.2827 \\
50 & -0.4653 & -1.3745 & 0.6111 \\
\hline
\multicolumn{4}{l}{Offset $a_0/\epsilon = -1.4459$} \\
\end{longtable}

\subsection{Driven Morse Oscillator}

For the Driven Morse Oscillator, the forcing protocol is given by
\begin{equation}
f(t)=
    \begin{cases}
        a_0 + \sum_{i = 1}^N a_i \sin(\omega_i t + \theta_i) & \text{if } t < t_c \\
        0 & \text{if } t \geq t_c.
    \end{cases}
\end{equation}
 The following table displays the discovered parameters $a_0, a_i, \omega_i, \theta_i$ for the transition $(0, 8~ \mathrm{a.u.})\rightarrow (0.8~\mathrm{a.u.}, 0)$ shown in Figure~\ref{fig:driven2}a. The cutoff time in this case is 11 periods $t_c= 11T = 3824.7~\mathrm{a.u.}$. The amplitudes $a_i$ and frequencies $\omega_i$ are scaled by $\epsilon = 0.00165$~a.u. and $\Omega = 0.01807$~a.u., the amplitude and frequency of the cosine drive, to highlight the relative amplitudes and frequencies and allow for more significant digits to be displayed.

\begin{longtable}{rrrr}
\hline
$i$ & $a_i/\epsilon$ & $\omega_i/\Omega$ & $\theta_i$ (rad) \\
\hline
\endfirsthead
\hline
$i$ & $a_i/\epsilon$ & $\omega_i/\Omega$ & $\theta_i$ (rad) \\
\hline
\endhead
\hline
\endfoot
1 & 2.6199 & 0.9045 & -1.7366 \\
2 & 1.9893 & -0.2759 & 1.8171 \\
3 & -1.9478 & 0.6115 & 1.3055 \\
4 & -1.9305 & -0.7971 & -0.3051 \\
5 & -1.7296 & 0.6324 & 0.2381 \\
6 & 1.4356 & -0.1618 & -0.6466 \\
7 & -1.3315 & -1.0705 & -0.7251 \\
8 & 1.1638 & -0.3040 & -0.2269 \\
9 & 1.1578 & -0.2037 & -0.3401 \\
10 & 1.0605 & 1.4456 & 0.6256 \\
11 & -1.0172 & -0.6663 & -1.2952 \\
12 & -0.9963 & -0.4822 & -1.5403 \\
13 & -0.9819 & 0.8179 & 0.2081 \\
14 & 0.9641 & -0.1368 & 1.1450 \\
15 & -0.9392 & 0.0476 & 2.8561 \\
16 & 0.8446 & -1.2015 & -1.8759 \\
17 & 0.8392 & 1.3486 & 0.6002 \\
18 & 0.8391 & -2.1126 & 0.5778 \\
19 & -0.8088 & 2.1178 & 1.0349 \\
20 & -0.7348 & 0.5441 & -0.3597 \\
21 & -0.6770 & -2.0320 & 1.4592 \\
22 & -0.6604 & 0.3855 & -0.8270 \\
23 & -0.6326 & -0.4717 & -2.2207 \\
24 & -0.6161 & -1.0962 & -0.4787 \\
25 & 0.5444 & 0.0509 & 1.6016 \\
26 & 0.5385 & 0.7675 & 0.3206 \\
27 & 0.5280 & 0.8520 & -0.3432 \\
28 & -0.5012 & 0.5635 & -0.9883 \\
29 & -0.4555 & 1.7944 & 0.6474 \\
30 & 0.4395 & -0.8316 & 0.8883 \\
31 & 0.3594 & -2.3229 & 0.4457 \\
32 & -0.3390 & -1.4411 & -1.4445 \\
33 & -0.3372 & -1.2224 & 0.4493 \\
34 & -0.3369 & 0.4727 & -0.9294 \\
35 & 0.3053 & 1.1119 & 0.3448 \\
36 & -0.2829 & -0.7694 & -0.4412 \\
37 & 0.2720 & 1.1802 & 0.4172 \\
38 & 0.2047 & -0.2551 & -0.8820 \\
39 & 0.1997 & 0.3166 & 0.5565 \\
40 & 0.1749 & -0.7782 & -1.3805 \\
41 & 0.1593 & -0.4545 & -0.0992 \\
42 & -0.1570 & 0.4716 & -1.3078 \\
43 & -0.1458 & 1.8681 & 0.4102 \\
44 & -0.1444 & 2.4279 & -0.6879 \\
45 & -0.1113 & 1.4410 & -0.6606 \\
46 & 0.1004 & 1.8747 & -0.0529 \\
47 & 0.0664 & 1.2850 & -0.0577 \\
48 & 0.0158 & 0.3523 & -0.4682 \\
49 & -0.0135 & 1.3270 & -0.2805 \\
50 & 0.00087 & 0.8397 & 0.5960 \\
\hline
\multicolumn{4}{l}{Offset $a_0/\epsilon  = -0.8274$} \\
\end{longtable}

The following table displays the discovered parameters $a_0, a_i, \omega_i, \theta_i$ for the transition $(0, 8~\mathrm{a.u.})\rightarrow (2.2~\mathrm{a.u.}, 0)$ shown in Figure~\ref{fig:driven2}b. The cutoff time in this case is 42 periods $t_c= 42T = 14603.4
~\mathrm{a.u}$. 

\begin{longtable}{rrrr}
\hline
$i$ & $a_i/\epsilon $ & $\omega_i/\Omega$ & $\theta_i$ (rad) \\
\hline
\endfirsthead
\hline
$i$ & $a_i/\epsilon $ & $\omega_i/\Omega$ & $\theta_i$ (rad) \\
\hline
\endhead
\hline
\endfoot
1 & 2.4940 & 1.7087 & -0.4621 \\
2 & -2.2238 & -1.2292 & 0.5524 \\
3 & 1.9482 & 0.9843 & 0.1148 \\
4 & 1.6028 & 0.5397 & 0.8928 \\
5 & -1.5566 & 0.9091 & 0.6066 \\
6 & -1.5437 & -0.7026 & 0.1315 \\
7 & -1.5329 & -1.1807 & 0.5227 \\
8 & -1.4185 & 0.4787 & 0.5676 \\
9 & -1.3480 & -0.6728 & 0.7463 \\
10 & -1.3107 & -0.4934 & -0.4520 \\
11 & -1.2752 & -0.7871 & 0.1696 \\
12 & 1.2661 & -1.3251 & -1.2962 \\
13 & 1.2545 & -0.6899 & 0.9917 \\
14 & -1.2512 & -0.8856 & -0.6138 \\
15 & 1.2505 & 0.9987 & 1.3102 \\
16 & -1.2219 & -1.2099 & 2.7111 \\
17 & -1.2050 & 0.8291 & 0.2422 \\
18 & 1.0946 & 0.4183 & 0.5047 \\
19 & 1.0877 & -1.0221 & 1.6805 \\
20 & 1.0868 & -0.6335 & 1.4607 \\
21 & -1.0338 & 0.2710 & 1.2887 \\
22 & -0.9877 & 1.4908 & -0.2962 \\
23 & -0.9704 & 0.3333 & -0.0527 \\
24 & 0.9426 & 0.6398 & 0.3278 \\
25 & -0.8714 & -0.3675 & 0.5016 \\
26 & -0.8318 & -1.5201 & -2.1668 \\
27 & -0.7699 & 1.2084 & 0.4265 \\
28 & -0.6960 & -0.2312 & -1.4208 \\
29 & -0.6864 & 0.0832 & -1.0100 \\
30 & -0.6823 & 0.2199 & 0.6212 \\
31 & 0.6739 & -0.7416 & -0.2125 \\
32 & -0.6475 & -0.7282 & 0.2232 \\
33 & -0.6120 & -0.4209 & 1.2273 \\
34 & 0.6032 & 0.0941 & -0.5127 \\
35 & -0.5841 & 1.9850 & -0.3367 \\
36 & 0.5494 & -1.3768 & 0.2604 \\
37 & -0.5260 & 0.4271 & 0.7127 \\
38 & 0.4618 & -0.2923 & 0.9234 \\
39 & 0.4499 & 0.4889 & 0.9648 \\
40 & -0.4344 & 0.3445 & 1.5406 \\
41 & 0.3702 & 0.5431 & 0.0421 \\
42 & 0.3390 & -0.4777 & -0.7632 \\
43 & -0.3347 & -0.5157 & -1.1488 \\
44 & 0.3152 & -1.1990 & 2.6962 \\
45 & 0.3120 & -1.4491 & 0.1306 \\
46 & 0.3014 & 0.9735 & 0.2141 \\
47 & 0.2578 & 2.5464 & 0.1248 \\
48 & -0.2149 & 0.6243 & 0.1809 \\
49 & -0.0425 & -0.5404 & -0.5896 \\
50 & -0.0198 & 0.9073 & 1.3429 \\
\hline
\multicolumn{4}{l}{Offset $a_0/\epsilon  = -0.9072$} \\
\end{longtable}

\subsection{Bismuth Phonon system}

The forcing protocols discovered for the Bismuth phonon system can all be described by

  \begin{align}
         \begin{cases}
        a_0 + \sum_{i=1}^N a_i \sin(\omega_i t + \theta_i) & \text{if } t < 7 ps, \\
        0 & \text{if } t \geq 7 ps. \nonumber
    \end{cases} 
  \end{align} 

  The forcing has units of $\sqrt{\mathrm{amu}/\mathrm{\r{A}}}/\mathrm{ps}$ and time is in ps. Thus, $a_i, \omega_i$s and $\theta_i$s have units of $\sqrt{\mathrm{amu}/\mathrm{\r{A}}}/\mathrm{ps}$, radians/ps and radians respectively. The following table displays the parameters for the protocol which generates the trajectory in Figure \ref{fig:sradda_reference},  obtained by optimizing Equation \ref{eq:opt_dissipation}. 

\begin{longtable}{rrrr}
\hline
$i$ & $a_i$ & $\omega_i$ & $\theta_i$ (rad) \\
\hline
\endfirsthead
\hline
$i$ & $a_i$ & $\omega_i$ & $\theta_i$ (rad) \\
\hline
\endhead
\hline
\endfoot
1 & 1.9432 & 16.2625 & 0.9263 \\
2 & 1.8869 & 1.9094 & 0.1250 \\
3 & 1.7907 & 18.5741 & -0.9576 \\
4 & 0.5192 & 0.0400 & -0.0043 \\
5 & 0.5190 & 0.0356 & -0.0045 \\
6 & 0.4663 & -0.1936 & -0.0045 \\
7 & 0.4574 & -0.1971 & -0.0040 \\
8 & 0.4386 & 0.0664 & -0.0044 \\
9 & 0.4237 & 0.0717 & -0.0045 \\
10 & 0.4227 & -0.2107 & -0.0040 \\
11 & 0.4084 & 0.0776 & -0.0076 \\
12 & 0.4057 & -0.2187 & -0.0024 \\
13 & 0.4018 & -0.2197 & -0.0047 \\
14 & 0.3878 & 0.0863 & -0.0082 \\
15 & 0.3744 & 0.0912 & -0.0050 \\
16 & 0.3600 & 0.0979 & -0.0078 \\
17 & 0.3314 & 0.1131 & -0.0059 \\
18 & 0.3285 & 0.1154 & -0.0061 \\
19 & 0.3251 & 0.1170 & -0.0041 \\
20 & 0.3197 & 0.1209 & -0.0067 \\
21 & 0.3070 & -0.2809 & -0.0015 \\
22 & 0.3051 & -0.2829 & $-5.1560\times10^{-4}$ \\
23 & 0.2848 & 0.1451 & -0.0032 \\
24 & 0.2684 & 0.1587 & -0.0044 \\
25 & 0.2683 & 0.1591 & -0.0036 \\
26 & 0.2669 & 0.1607 & -0.0056 \\
27 & -0.2563 & 0.3309 & 0.0029 \\
28 & 0.2496 & 0.1784 & -0.0035 \\
29 & 0.2223 & 7.0916 & -0.0105 \\
30 & 0.2220 & 0.2136 & -0.0063 \\
31 & -0.2205 & 0.3656 & 0.0013 \\
32 & 0.2193 & 0.2161 & -0.0064 \\
33 & -0.2168 & 0.3695 & 0.0018 \\
34 & 0.2110 & 0.2298 & -0.0034 \\
35 & -0.2102 & 0.3765 & 0.0012 \\
36 & -0.2052 & 0.3825 & $-4.2259\times10^{-4}$ \\
37 & -0.1997 & 0.3899 & $-3.0706\times10^{-4}$ \\
38 & -0.1921 & 0.3978 & 0.0013 \\
39 & -0.1917 & 0.4007 & $-9.0476\times10^{-4}$ \\
40 & -0.1848 & 0.4101 & -0.0028 \\
41 & 0.1803 & 0.2791 & -0.0034 \\
42 & 0.1733 & 0.2898 & -0.0057 \\
43 & 0.1558 & 0.3581 & -0.0027 \\
44 & 0.1364 & 0.4405 & $-5.0232\times10^{-4}$ \\
45 & 0.1359 & 0.4447 & -0.0039 \\
46 & 0.1234 & 0.5189 & 0.0015 \\
47 & 0.1162 & 0.5812 & 0.0024 \\
48 & 0.1082 & 0.8156 & 0.0180 \\
49 & 0.1066 & 0.7883 & 0.0185 \\
50 & 0.1065 & 0.6703 & 0.0073 \\
\hline
\multicolumn{4}{l}{Offset $a_0 = -1.3310$} \\
\end{longtable}

The following table displays the parameters for the fluence-optimized protocol which generates the green trajectory in Figure \ref{fig:energy_sparsity},  obtained by optimizing Equation \ref{eq:opt_sparsity}. 

\begin{table}[htbp]
\begin{tabular}{rrrr}
\hline
$i$ & $a_i$ & $\omega_i$ & $\theta_i$ (rad) \\
\hline
1 & 2.1992 & 1.7782 & 0.1068 \\
2 & 1.7797 & 0.1355 & -0.9770 \\
3 & 1.7683 & 16.2666 & 0.9590 \\
4 & 1.5179 & 18.8950 & -0.9427 \\
5 & 0.6161 & 0.9242 & -0.3580 \\
6 & -0.2568 & 14.0441 & -0.6246 \\
7 & -0.1960 & 16.4769 & -2.1814 \\
8 & 0.1350 & -6.4093 & 1.4197 \\
9 & -0.0725 & 13.4267 & -2.9869 \\
10 & -0.0495 & 26.2900 & -0.6517 \\
\hline
\multicolumn{4}{l}{Offset $a_0 = 0.0702$} \\
\hline
\end{tabular}
\end{table}

The sparse protocols are concise enough to be displayed in the main text as Equations \ref{eq:sparse_1} and \ref{eq:sparse_2}.

\section{Stroboscopic Poincar\'e maps from continuous trajectories}

We restate the equation of motion for the driven Morse oscillator,
\begin{align}
\quad& m\ddot{X} = -\frac{\partial U}{\partial X} + \epsilon \cos(\Omega t)~~~.
\end{align}

The driving term $\epsilon \cos(\Omega t)$ destroys the periodic orbits of the undriven Morse oscillator. However, since the drive itself is periodic ($ \cos(\Omega t) = \cos(\Omega t + 2n\pi)$ for $n \in \mathbb{Z}$), the motion is quasi-periodic. A trajectory that passes through $(X=x_0, P=p_0)$ at time $t + nT$ follows the same path as one that passes through $(X=x_0, P=p_0)$ at time $t$.

 \begin{figure}[ht!]
    \centering 
\includegraphics[width=\linewidth]{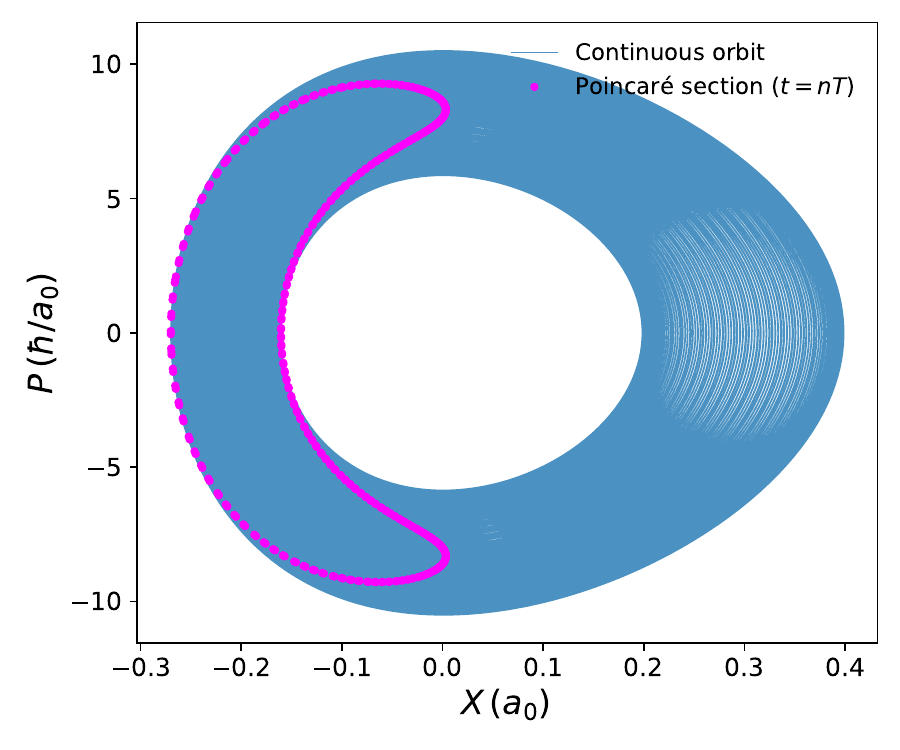}
    \caption{ Continuous orbit and Poincar\'{e} section of the driven Morse oscillator over 400 drive periods ($T = 2\pi/\Omega = 347.7$~a.u.) for the initial condition  ($X = 0, P = 8$ a.u.). 
}
    \label{fig:appendix_1}
\end{figure}

The complete continuous trajectories typically fill an annulus in the $(X, P)$ plane (See Figure \ref{fig:appendix_1} )
Sampling the trajectory once per drive period $T= 2\pi/\Omega$ gives a simple but equivalent representation in the $(X, P)$ plane. In Figure~\ref{fig:appendix_1}, the magenta dots show the trajectory with initial condition $X = 0$, $P = 8$~a.u. sampled in this way. 
These stroboscopic samples lie on a single closed curve, which is the Poincar\'{e} section of the dynamics in the
extended phase space $(X, P, \Omega t \bmod 2\pi)$. This curve is the representation used for the target distributions in the main text.

\section*{References}
\bibliography{aapmsamp}

\end{document}